\documentclass[twocolumn,twocolappendix,tighten]{aastex701}
\usepackage{graphicx,amsmath,amsfonts,amssymb,multirow,mathrsfs,ulem}
\usepackage{hyperref}
\usepackage{epstopdf}

\begin{document}

\title{Data-Driven Bayesian Joint Constraints on Fuzzy Dark Matter from Dwarf Galaxies}

\correspondingauthor{Yan Gong}
\email{gongyan@bao.ac.cn}

\author[0009-0004-4092-3931]{Jianxiang Liu}
\affiliation{National Astronomical Observatories, Chinese Academy of Sciences, 20A Datun Road, Beijing 100101, China}
\affiliation{School of Astronomy and Space Sciences, University of Chinese Academy of Sciences, \\No.19A Yuquan Road, Beijing 100049, China}
\email{liujx@bao.ac.cn}

\author[0000-0003-0709-0101]{Yan Gong}
\affiliation{National Astronomical Observatories, Chinese Academy of Sciences, 20A Datun Road, Beijing 100101, China}
\affiliation{School of Astronomy and Space Sciences, University of Chinese Academy of Sciences, \\No.19A Yuquan Road, Beijing 100049, China}
\affiliation{Science Center for Chinese Space Station Survey Telescope, National Astronomical Observatories, \\Chinese Academy of Sciences, 20A Datun Road, Beijing 100101, China}
\email{gongyan@bao.ac.cn}

\begin{abstract}
Fuzzy dark matter (FDM) exhibits distinctive wave-like behavior on small scales, making dwarf galaxies sensitive probes of FDM properties, especially the particle mass $m_{\mathrm{FDM}}$.
However, existing constraints based on the dark matter (DM) density profiles of dwarf galaxies often rely on assumptions such as the parametric soliton profile, simulation-calibrated soliton--halo relation, and specific treatments of baryonic effects.
Here, we propose a data-driven Bayesian method  to constrain the FDM particle mass that does not require these assumptions. This method combines mass-modeling inference from stellar data with self-consistent FDM halo reconstruction using appropriate superpositions of energy eigenmodes. 
For each $m_{\mathrm{FDM}}$, we identify the subset of DM density profiles allowed by the stellar data that can be 
self-consistently reconstructed, enabling direct Bayesian inference of the FDM particle mass.  
Applying this framework to the dwarf galaxies, i.e., Leo~II, Draco, and Fornax, with their DM density profiles inferred using a higher-order Jeans method, the joint constraint of the three dwarf galaxies gives $m_{\mathrm{FDM}}> 2.4\times10^{-21}~\mathrm{eV}$ and $1.2\times10^{-21}~\mathrm{eV}$ at 95\% confidence level (CL) and $20{:}1$ posterior ratio (PR), respectively. Additionally, our method is readily applicable to other dwarf galaxies and mass-modeling approaches, and can be straightforwardly combined with other probes to obtain more stringent joint constraints. For instance, we find that the joint constraint with Lyman-$\alpha$ forest data can further reach to $m_{\mathrm{FDM}}> 3.4\times10^{-21}~\mathrm{eV}$ and $1.6\times10^{-21}~\mathrm{eV}$ at 95\% CL and $20{:}1$ PR, respectively.
\end{abstract}


\section{Introduction} \label{sec1}
Fuzzy dark matter (FDM), composed of ultralight scalar particles with a mass of $m_{\mathrm{FDM}}\sim 10^{-22}~\mathrm{eV}$, is an intriguing dark matter (DM) candidate~\citep{2000PhRvL..85.1158H,2016PhR...643....1M,2017PhRvD..95d3541H,2021ARA&A..59..247H,2025arXiv250700705E}.
Its extremely low mass leads to wave-like behavior and quantum pressure on galactic and subgalactic scales, resulting in several features that distinguish it from conventional cold dark matter (CDM), such as cored DM halos and the suppression of structure formation and the matter power spectrum on small scales~\citep{2000PhRvL..85.1158H,2017PhRvD..95d3541H,2021ARA&A..59..247H}. 
As the FDM particle mass decreases, FDM becomes increasingly fuzzy, leading to more prominent cores and stronger suppression of small-scale structures. 
Therefore, these properties and the corresponding observational probes can be used to study and constrain FDM~\citep{2021ARA&A..59..247H,2025arXiv250700705E,2026arXiv260728564N}.

The suppression of structure formation and the matter power spectrum on small scales in FDM can be probed by observations such as the abundance of satellite galaxies~\citep{2021PhRvL.126i1101N,2025ApJ...986..127N,2026ApJ..1000...88L} and the Lyman-$\alpha$ forest~\citep{2017MNRAS.471.4606A,2017PhRvD..96l3514K,2017PhRvL.119c1302I,2021PhRvL.126g1302R,2026JCAP...09..051L}, thereby constraining the FDM particle mass. 
Meanwhile, the cored DM halo structure, composed of FDM, can be effectively probed using the DM density profiles of dwarf galaxies, whose strong dark matter dominance makes them excellent laboratories for this purpose~\citep{2015MNRAS.451.2479M,2017MNRAS.468.1338C,2020ApJ...893...21S,2021ApJ...912L...3H,2023A&A...676A..63B,2025PhRvL.134o1001Z,2026PhRvD.113b3055T,2026PhRvD.114b3043Z,2026arXiv260307175W,2026arXiv260401278C,2026arXiv260728564N}.

However, in practice, most constraints on FDM from DM density profiles assume a parametric soliton profile~\citep{2014NatPh..10..496S,2017MNRAS.468.1338C,2021ApJ...912L...3H,2026arXiv260307175W}, often together with a soliton--halo relation derived from simulations~\citep{2014PhRvL.113z1302S,2017MNRAS.468.1338C,2021ApJ...912L...3H,2022MNRAS.511..943C,2025PhRvL.135f1002L}. 
Consequently, these constraints can be sensitive to modeling assumptions and simulation details, including numerical convergence~\citep{2025PhRvL.135f1002L,2026LRCA...12....1S}, baryonic effects~\citep{2014Natur.506..171P,2016MNRAS.459.2573R,2018MNRAS.478.2686C,2019PhRvL.123n1301M,2020PhRvD.101h3518V}, halo assembly history~\citep{2022MNRAS.511..943C,2022PhRvD.105b3512Y}, and long-term dynamical evolution~\citep{2022MNRAS.511..943C,2025MNRAS.540.2653C}.

In this work, we propose a data-driven Bayesian method that does not rely on the assumptions mentioned above and can quantitatively assess how strongly each FDM particle mass is supported by the stellar data of dwarf galaxies. 
Specifically, several representative and high-quality dwarf galaxies are selected, and for each galaxy, we infer an ensemble of DM density profiles consistent with the stellar data using a higher-order Jeans method.
Then, for a given $m_{\rm FDM}$, we identify the subset of these profiles that can be self-consistently reconstructed using the eigenmode-based method, which allows us to perform direct Bayesian inference of $m_{\rm FDM}$ from the stellar data. Besides, our framework does not depend on specific dwarf galaxies or mass-modeling methods, and can be easily used in the joint constraints with the data from other probes to significantly improve the constraint strength.

This paper is organized as follows. 
In Section~\ref{sec2}, we describe the mass modeling and data, FDM halo reconstruction, and Bayesian inference method we adopt; the constraints and results are discussed in Section~\ref{sec3}; Section~\ref{sec4} provides a summary of this work. 

\section{Data and Methodology} \label{sec2}
\subsection{Mass Modeling and Data} \label{sec2.1}
To constrain FDM using the DM density profiles of dwarf galaxies, we first need to determine the ensemble of DM density profiles allowed by their observational data, which will serve as the input for the subsequent FDM halo reconstruction. 
We use \texttt{GravSphere2} \footnote{ \url{https://github.com/dadams42/GravSphere2}}~\citep{2017MNRAS.471.4541R,2018MNRAS.481..860R,2020MNRAS.498..144G,2021MNRAS.505.5686C,2025A&A...693A.104B,2026A&A...705A.212B} to perform Jeans analyses of the photometric and kinematic measurements of the stellar populations, thereby inferring the underlying gravitational potential and obtaining an ensemble of DM density profiles consistent with the observations. 

\texttt{GravSphere2} solves the spherical, nonrotating, steady-state Jeans equations by combining a bin-free treatment of individual stellar tracers with higher-order velocity information, and samples the resulting posterior using the nested sampler \texttt{dynesty}\footnote{ \url{https://dynesty.readthedocs.io/en/v3.1.0/}}~\citep{2019S&C....29..891H,2020MNRAS.493.3132S,sergey_koposov_2026_21417233}. 
It has been shown that, even with only $\sim100$ line-of-sight tracers, the true density profile can be recovered within the $95\%$ confidence level (CL) over the radial range $0.1R_{1/2}  \lesssim r \lesssim 10R_{1/2} $, where $R_{1/2}$ is the projected half-light radius. 
For the DM density profile, we adopt the flexible coreNFWtides model~\citep{2016MNRAS.459.2573R,2018MNRAS.481..860R}, which introduces four additional parameters relative to the canonical NFW profile~\citep{1997ApJ...490..493N} and thereby allows greater flexibility in both the inner and outer density distributions. 
The resulting nested sampling output provides a set of weighted posterior samples $\{(\boldsymbol{\theta}_i,w_i)\}$, where $\boldsymbol{\theta}_i$ includes the DM density profile parameters $\boldsymbol{\theta}_{\mathrm{DM},i}$ together with all remaining model parameters, and $w_i$ is the corresponding posterior weight.

We select three dwarf spheroidal galaxies as representative systems: Leo~II ($R_{1/2}\simeq0.2~\mathrm{kpc}$;~\citealt{2017AJ....153..254S}), Draco ($R_{1/2}\simeq0.2~\mathrm{kpc}$;~\citealt{2015MNRAS.448.2717W}), and Fornax ($R_{1/2}\simeq0.7~\mathrm{kpc}$;~\citealt{2009AJ....137.3100W}) \footnote{We use the public photometric and spectroscopic data compilation from \texttt{GravSphere}: \url{https://github.com/justinread/gravsphere}.
Our Jeans analyses use 188, 510, and 2578 stellar kinematic tracers for Leo II, Draco, and Fornax, respectively.}.
Leo~II is well approximated as a spherically symmetric system~\citep{2020ApJ...904...45H}, shows no significant evidence for rotation or tidal disruption~\citep{2007AJ....134..566K,2017ApJ...836..202S}, and has a relatively well-constrained cuspy inner DM density profile~\citep{2019MNRAS.484.1401R}, making it particularly suitable for constraining FDM~\citep{2025PhRvL.134o1001Z}.
Draco similarly favors a cuspy inner DM density profile~\citep{2018MNRAS.481..860R,2019MNRAS.484.1401R}, and we include it as a second cuspy system for comparison with Leo~II.
By contrast, Fornax has a substantially lower central DM density, consistent with a shallower, cored profile~\citep{2019MNRAS.484.1401R}, providing a complementary case to the two cuspy systems.
Further details of the Jeans analysis are provided in Appendix~\ref{appA}.

\subsection{FDM Halo Reconstruction} \label{sec2.2}
In the non-relativistic limit, FDM can be described by a complex scalar field $\psi(\boldsymbol{x},t)$ that obeys the Schr$\rm \ddot{o}$dinger--Poisson equations~\citep{2021ARA&A..59..247H},
\begin{equation}
\label{eq1}
\begin{aligned}
i\hbar\frac{\partial\psi}{\partial t}
&=
\left(
-\frac{\hbar^2}{2m_{\mathrm{FDM}}}\nabla^2
+
m_{\mathrm{FDM}}\Phi
\right)\psi, \\
\nabla^2\Phi
&=
4\pi G\rho,
\qquad
\rho=m_{\mathrm{FDM}}|\psi|^2.
\end{aligned}
\end{equation}
Here, $\rho$ is the DM mass density and $\Phi$ is the gravitational potential.
For the spherically symmetric systems considered here, we assume approximate stationarity, such that $\rho$ and $\Phi$ can be treated as time independent, allowing the wave function to be expanded in eigenstates of the corresponding fixed gravitational potential~\citep{2022PhRvD.105b3512Y,2025PhRvL.134o1001Z}.

Given an input DM density profile $\rho_{\mathrm{in}}(r)$ inferred from the Jeans analysis of stellar data, to construct an FDM halo consistent with this profile, or equivalently its wave function, we first determine the corresponding gravitational potential $\Phi(r)$ through the Poisson equation and then expand the wave function in a basis of eigenstates,
\begin{equation}
\psi_{nlm}(\boldsymbol{x},t)
=
\frac{u_{nl}(r)}{r}
Y_l^m(\theta,\phi)
\exp\left(-\frac{iE_{nl}t}{\hbar}\right),
\end{equation}
where $u_{nl}(r)$, $Y_l^m$, and $E_{nl}$ denote the radial eigenfunction, spherical harmonic, and eigenenergy, respectively.
The corresponding radial eigenvalue equation is
\begin{equation}
-\frac{\hbar^2}{2m_{\mathrm{FDM}}}
\left[
\frac{\mathrm{d}^2}{\mathrm{d}r^2}
-
\frac{l(l+1)}{r^2}
\right]
u_{nl}
+
m_{\mathrm{FDM}}\Phi u_{nl}
=
E_{nl}u_{nl}.
\end{equation}
After averaging over random phases or over time, the reconstructed density $\rho_{\mathrm{rec}}(r)$ can be expressed as a non-negative superposition of the corresponding eigenstate density profiles with coefficients $a_{nl}$,
\begin{equation}
\rho_{\mathrm{rec}}(r)
=
\frac{m_{\mathrm{FDM}}}{4\pi r^2}
\sum_{n,l}
(2l+1)
|a_{nl}|^2
u_{nl}^2(r),
\qquad
|a_{nl}|^2\geq 0.
\end{equation}
Therefore, if an input density profile $\rho_{\mathrm{in}}(r)$ is compatible with an approximately stationary FDM halo for a given $m_{\mathrm{FDM}}$, there must exist a set of coefficients $a_{nl}$ satisfying
\begin{equation}
\rho_{\mathrm{rec}}(r)
\simeq
\rho_{\mathrm{in}}(r).
\end{equation}
We perform the reconstruction described above using \texttt{jaxsp}\footnote{\url{https://github.com/timzimm/jaxsp}}~\citep{2025PhRvL.134o1001Z}.
For a given $\rho_{\mathrm{in}}(r)$, corresponding to a given set of coreNFWtides profile parameters, we numerically calculate the gravitational potential and the eigenstates over a sufficiently broad radial range~\citep{2022PhRvD.105b3512Y}.
Once the eigenstates are obtained, we determine the optimal coefficients $a_{nl}$ by minimizing the symmetric Jensen--Shannon divergence (JSD;~\citealt{2025PhRvL.134o1001Z}) between $\rho_{\mathrm{rec}}(r)$ and $\rho_{\mathrm{in}}(r)$, as implemented in \texttt{jaxsp}, which quantifies their overall difference in shape, with smaller values indicating a closer match.
The minimization is performed over $r\gtrsim0.1R_{1/2}$, where the DM density profile inferred by \texttt{GravSphere2} is well constrained.

\begin{figure}
	\centering
	\begin{minipage}{\linewidth}
		\centering
		\includegraphics[width=\linewidth]{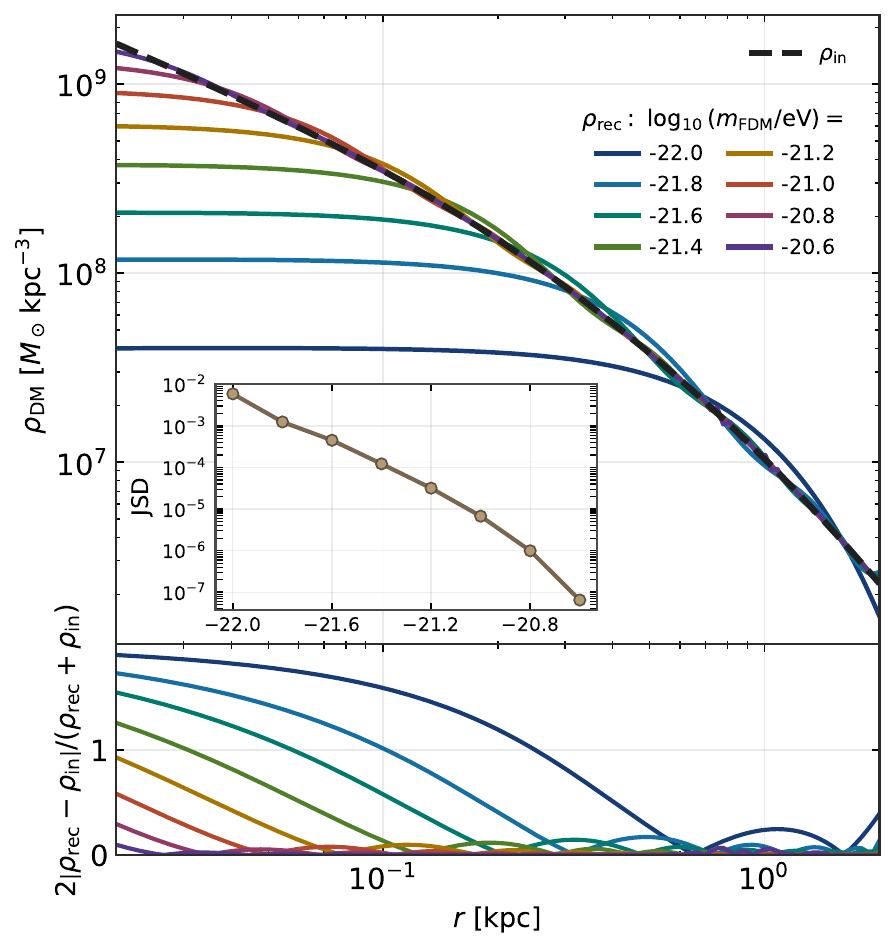}	
	\end{minipage}
    \caption{
    FDM halo reconstruction of a representative DM density profile. 
    The dashed black curve shows the input density profile $\rho_{\mathrm{in}}$, while the colored curves show the reconstructed profiles $\rho_{\mathrm{rec}}$. 
    The inset gives the corresponding JSD, and the lower panel shows the symmetric relative difference between $\rho_{\mathrm{rec}}$ and $\rho_{\mathrm{in}}$. 
    As $m_{\mathrm{FDM}}$ increases, the reconstruction progressively resolves the cuspy inner density profile.}
    \label{cusp_profile_scan.pdf}
\end{figure}

\begin{figure*}
	\centering
	\begin{minipage}{\linewidth}
		\centering
		\includegraphics[width=\linewidth]{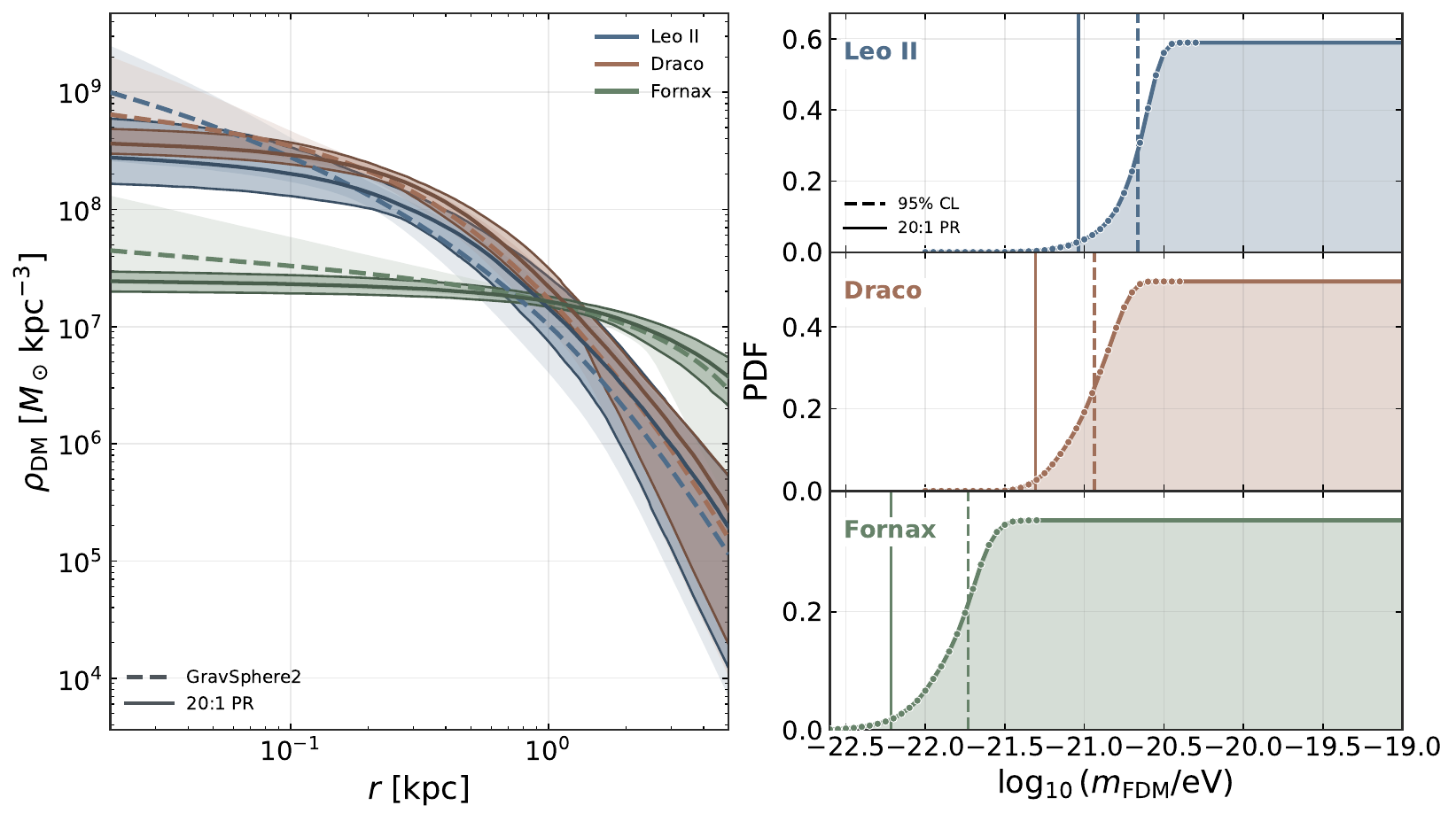}	
	\end{minipage}
    \caption{{\it Left panel}: $95\%$ CL regions of the DM density profiles inferred with \texttt{GravSphere2} (dashed curves with light shaded regions) for Leo~II, Draco, and Fornax, and the solid curves with dark shaded regions denote the $20{:}1$ PR constraint results. {\it Right panel}: the probability density functions (PDFs) of $\log_{10}(m_{\mathrm{FDM}}/\mathrm{eV})$ for Leo~II, Draco, and Fornax. The circular markers indicate the discrete FDM particle masses at which the reconstruction is performed and the PDF is evaluated. The dashed and solid vertical lines denote the $95\%$ CL and $20{:}1$ PR constraints, respectively.
    }
    \label{three_galaxy_profiles_posteriors.pdf}
\end{figure*}

As illustrated in Figure~\ref{cusp_profile_scan.pdf}, for smaller $m_{\mathrm{FDM}}$, the FDM becomes increasingly fuzzy, limiting its ability to reproduce the inner structure of $\rho_{\mathrm{in}}(r)$.
Only for sufficiently large $m_{\mathrm{FDM}}$, such a reconstruction can become possible.
To determine quantitatively whether a reconstruction is successful, the JSD provides a natural measure of the overall agreement between $\rho_{\mathrm{rec}}(r)$ and $\rho_{\mathrm{in}}(r)$.
However, since a global statistic alone may not adequately characterize the reconstruction quality in the innermost region, we additionally define the symmetric relative difference at the minimum fitting radius,
\begin{equation}
d_{\min}
=
\frac{
2\left|
\rho_{\mathrm{rec}}(r_{\min})
-
\rho_{\mathrm{in}}(r_{\min})
\right|
}{
\rho_{\mathrm{rec}}(r_{\min})
+
\rho_{\mathrm{in}}(r_{\min})
}.
\end{equation}
We therefore adopt the joint reconstruction criteria $\mathrm{JSD}\leq10^{-5}$ and $d_{\min}\leq0.1$ in the analysis.
Only reconstructions satisfying both criteria are regarded as successful self-consistent reconstructions.
Further details of the FDM reconstruction are provided in Appendix~\ref{appB}.

\subsection{Bayesian Inference} \label{sec2.3}
Within the FDM framework, for a given $m_{\mathrm{FDM}}$, some of the DM density profiles allowed by \texttt{GravSphere2} for a given dwarf galaxy may not be successfully reconstructed using the procedure described above.
In this case, the corresponding region of the DM profile parameter space is physically inadmissible for that value of $m_{\mathrm{FDM}}$.
For a given dwarf galaxy, we therefore estimate the posterior as
\begin{equation}
p(\boldsymbol{\theta},m_{\mathrm{FDM}}\mid D)
\propto
\mathcal{L}(D\mid\boldsymbol{\theta},m_{\mathrm{FDM}})
\pi(\boldsymbol{\theta})
\pi(m_{\mathrm{FDM}}),
\end{equation}
where $D$ denotes the stellar data, $\boldsymbol{\theta}$ denotes the parameters entering the Jeans analysis, and $\pi(\boldsymbol{\theta})$ and $\pi(m_{\mathrm{FDM}})$ are the corresponding priors.
The likelihood can be written as
\begin{equation}
\mathcal{L}(D\mid\boldsymbol{\theta},m_{\mathrm{FDM}})
\propto
\mathcal{L}_{\mathrm{GS2}}(D\mid\boldsymbol{\theta})
A_{m_{\mathrm{FDM}}}(\boldsymbol{\theta}_{\mathrm{DM}}),
\end{equation}
where $\mathcal{L}_{\mathrm{GS2}}(D\mid\boldsymbol{\theta})$ is the likelihood evaluated by \texttt{GravSphere2} from the stellar data, while
$A_{m_{\mathrm{FDM}}}(\boldsymbol{\theta}_{\mathrm{DM}})$ acts as a physical likelihood factor that encodes whether the corresponding DM density profile is physically admissible under FDM.
We set $A_{m_{\mathrm{FDM}}}(\boldsymbol{\theta}_{\mathrm{DM}})=1$ if the profile can be successfully reconstructed at the given $m_{\mathrm{FDM}}$, and $A_{m_{\mathrm{FDM}}}(\boldsymbol{\theta}_{\mathrm{DM}})=0$ otherwise.
Using the weighted posterior samples
$\{(\boldsymbol{\theta}_i,w_i)\}$
obtained from \texttt{GravSphere2}, we marginalize over
$\boldsymbol{\theta}$ to obtain
\begin{equation}
p(m_{\mathrm{FDM}}\mid D)
\propto
\pi(m_{\mathrm{FDM}})
\sum_i
w_i
A_{m_{\mathrm{FDM}}}(\boldsymbol{\theta}_{\mathrm{DM},i}).
\end{equation}

We adopt a prior uniform in $\log_{10}(m_{\mathrm{FDM}}/\mathrm{eV})$ with an upper bound of $-19$. 
By testing whether each weighted posterior sample can be self-consistently reconstructed at each $m_{\mathrm{FDM}}$, we then obtain the posterior distribution of the FDM particle mass.
For independent data sets, the marginalized likelihoods for the shared parameter $m_{\mathrm{FDM}}$ can be multiplied, enabling straightforward joint constraints from multiple dwarf galaxies and complementary probes~\citep{2021ApJ...917....7N,2021MNRAS.506.5848E}.
Further details of the Bayesian inference are provided in Appendix~\ref{appC}.

\section{Results and Discussion} \label{sec3}

\begin{figure}
	\centering
	\begin{minipage}{\linewidth}
		\centering
		\includegraphics[width=\linewidth]{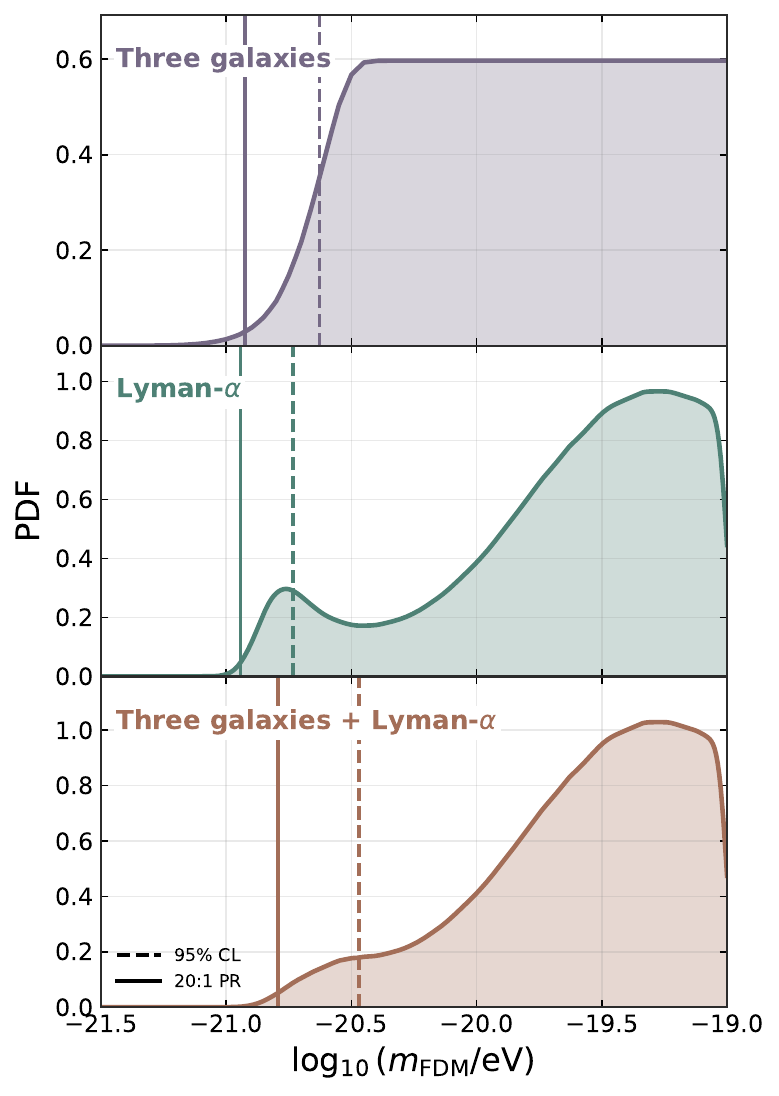}	
	\end{minipage}
    \caption{PDFs of $\log_{10}(m_{\mathrm{FDM}}/\mathrm{eV})$ from the joint analysis of the three dwarf galaxies (top), the Lyman-$\alpha$ forest alone (middle), and their combination (bottom). Dashed and solid vertical lines denote the $95\%$ CL and $20{:}1$ PR constraints, respectively.
    }
    \label{joint_lya_posteriors.pdf}
\end{figure}

After performing independent analyses of Leo~II, Draco, and Fornax, we present the resulting constraints in Figure~\ref{three_galaxy_profiles_posteriors.pdf}.
At 95\% CL, we obtain
$m_{\mathrm{FDM}}>2.2\times10^{-21}~\mathrm{eV}$,
$1.2\times10^{-21}~\mathrm{eV}$, and
$1.9\times10^{-22}~\mathrm{eV}$, respectively.
However, as shown in the right panel of Figure~\ref{three_galaxy_profiles_posteriors.pdf}, the posterior approaches a constant plateau at sufficiently large $m_{\mathrm{FDM}}$, where essentially all DM density profiles allowed by \texttt{GravSphere2} can be self-consistently reconstructed.
Consequently, the 95\% CL lower limit is sensitive to the adopted prior range in $m_{\mathrm{FDM}}$.
We therefore quote a posterior ratio of $20{:}1$ ($20{:}1$ PR), defined by the mass at which the posterior reaches $1/20$ of its maximum value.
This gives
$m_{\mathrm{FDM}}>9.2\times10^{-22}~\mathrm{eV}$,
$4.9\times10^{-22}~\mathrm{eV}$, and
$6.1\times10^{-23}~\mathrm{eV}$
for Leo~II, Draco, and Fornax, respectively.

In the left panel of Figure~\ref{three_galaxy_profiles_posteriors.pdf}, it shows that, from Leo~II through Draco to Fornax, the inferred inner DM density profiles (dashed curves with light shaded
regions) become progressively shallower and more cored, while the corresponding lower limits on $m_{\mathrm{FDM}}$ decrease accordingly.
This behavior directly reflects the physical basis of our method.
At smaller $m_{\mathrm{FDM}}$, the wave nature of FDM limits the inner structure that can be resolved, so only profiles with sufficiently shallow or cored inner structure can be reproduced.
If the stellar data strongly disfavor such profiles, the corresponding low FDM masses are therefore excluded.
As $m_{\mathrm{FDM}}$ increases, progressively steeper and more cuspy inner profiles can be reconstructed, until essentially all profiles allowed by the stellar data become admissible and the posterior approaches its high-mass plateau. 
The resulting inference is therefore intrinsically one-sided: it indicates how small $m_{\mathrm{FDM}}$ can be, rather than selecting a preferred FDM mass.
This is important because a shallow or cored inner DM profile need not originate from FDM alone, but can also arise from baryonic processes or other effects related to halo evolution~\citep{2014Natur.506..171P,2016MNRAS.459.2573R}.
By combining the full ensemble of observationally allowed DM profiles with the physical admissibility condition imposed by FDM, rather than attributing a particular core structure uniquely to FDM, our method provides a data-driven lower limit on $m_{\mathrm{FDM}}$ and is naturally suited to joint analyses of multiple dwarf galaxies and other probes.

Combining the three dwarf galaxies yields $m_{\mathrm{FDM}}>2.4\times10^{-21}~\mathrm{eV}$ and $1.2\times10^{-21}~\mathrm{eV}$ at $95\%$ CL and $20{:}1$ PR, respectively, improving the constraint by approximately $10\%-30\%$ relative to Leo~II alone as shown in the top panel of Figure~\ref{joint_lya_posteriors.pdf}.
We further explore the joint constraint with the Lyman-$\alpha$ forest analysis given in \cite{2026JCAP...09..051L} by multiplying the marginalized likelihoods for $\log_{10}(m_{\mathrm{FDM}}/\mathrm{eV})$.
Note that the strength of the Lyman-$\alpha$ constraint is significantly limited by the degeneracies between $m_{\mathrm{FDM}}$ and the thermal parameters of the intergalactic medium (IGM), as indicated in the middle panel of Figure~\ref{joint_lya_posteriors.pdf} as a ``bump" feature at low $m_{\rm FDM}$. 
When combining the two probes of dwarf galaxy density profile and Lyman-$\alpha$ forest, as shown in the bottom panel of Figure~\ref{joint_lya_posteriors.pdf}, it can effectively improve the constraint strength and gives $m_{\mathrm{FDM}}>3.4\times10^{-21}~\mathrm{eV}$ and $1.6\times10^{-21}~\mathrm{eV}$ at $95\%$ CL and $20{:}1$ PR, respectively. This corresponds to an improvement of approximately $50\%-80\%$ in terms of constraint power compared to the Lyman-$\alpha$ only case, which gives $m_{\mathrm{FDM}}>1.9\times10^{-21}~\mathrm{eV}$ and $1.1\times10^{-21}~\mathrm{eV}$ at $95\%$ CL and $20{:}1$ PR, respectively.
This indicates that the dwarf galaxy information can effectively compensate for the weakening of the Lyman-$\alpha$ constraint caused by the degeneracies, thereby significantly tightening the constraint, and our method provides a powerful and effective tool for the FDM research.

\section{Summary} \label{sec4}
We have developed a data-driven Bayesian framework to constrain FDM using stellar data.
The method combines DM density profiles inferred from stellar data with self-consistent FDM halo reconstruction using a superposition of energy eigenmodes, allowing the FDM particle mass to be inferred without assuming a parametric soliton profile, a soliton--halo relation, or specific treatments of baryonic effects.
Applying this framework to Leo~II, Draco, and Fornax, with their DM density profiles inferred using the higher-order Jeans method \texttt{GravSphere2}, we can put stringent constraint on the FDM particle mass.

We find that, combining the three dwarf galaxies gives $m_{\mathrm{FDM}}>2.4\times10^{-21}~\mathrm{eV}$ and $1.2\times10^{-21}~\mathrm{eV}$ at $95\%$ CL and $20{:}1$ PR, respectively. 
When further combining the Lyman-$\alpha$ forest data, the joint constraint can reach to $m_{\mathrm{FDM}}>3.4\times10^{-21}~\mathrm{eV}$ and $1.6\times10^{-21}~\mathrm{eV}$ at $95\%$ CL and $20{:}1$ PR, respectively. 
These improvements highlight the potential of combining multiple dwarf galaxies and complementary probes to constrain FDM.
More generally, our framework can be readily applied to other dwarf galaxies and other mass-modeling methods, and also make it possible to perform joint constraint with other probes.
\begin{acknowledgments}
J.X.L. and Y.G. acknowledge the support from the CAS Project for Young Scientists in Basic Research (No. YSBR-92), and National Key R\&D Program of China grant Nos. 2022YFF0503404. 
This work is also supported by science research grants from the China Manned Space Project with grant Nos. CMS-CSST-2025-A02.
\end{acknowledgments}

\appendix
\section{Jeans Analysis} \label{appA}

We adopt the coreNFWtides profile~\citep{2016MNRAS.459.2573R,2018MNRAS.481..860R}, which introduces four additional parameters,
$r_c$, $n$, $r_t$, and $\delta$, compared with the canonical two-parameter NFW profile~\citep{1997ApJ...490..493N}, providing greater flexibility in both the inner and outer halo regions.
The density profile is given by
\begin{equation}
\rho_\mathrm{cNFWt}(r)
=
\begin{cases}
\rho_\mathrm{cNFW}(r),
&
r<r_t,
\\
\rho_\mathrm{cNFW}(r_t)
\left(
\dfrac{r}{r_t}
\right)^{-\delta},
&
r\geq r_t,
\end{cases}
\end{equation}
where
\begin{equation}
\begin{aligned}
\rho_\mathrm{cNFW}(r)
&=
f^n(r)\rho_\mathrm{NFW}(r) \\
&+
\frac{
n f^{n-1}(r)
\left[1-f^2(r)\right]
}{
4\pi r^2 r_c
}
M_\mathrm{NFW}(<r),
\end{aligned}
\end{equation}
with
\begin{equation}
f(r)=\tanh\left(\frac{r}{r_c}\right).
\end{equation}
Here, $\rho_\mathrm{NFW}(r)$ and $M_\mathrm{NFW}(<r)$ are the density and enclosed mass profiles of the canonical NFW model, respectively.
The parameter $n$, ranging from $0$ to $1$, controls the transition from a cuspy to a cored inner profile, while $r_c$ sets the characteristic core scale.
At large radii, $r_t$ determines the onset of the tidal truncation and $\delta$ controls the logarithmic slope of the outer density profile.
The flexible coreNFWtides form is adopted to minimize sensitivity to the assumed halo profile.
The robustness of the reconstruction-based FDM constraint to alternative, free-form density parameterizations has been demonstrated in previous work~\citep[e.g. see][]{2025PhRvL.134o1001Z}.

The version of \texttt{GravSphere2} used in this work does not yet self-consistently model uncertain membership probabilities for individual tracers together with a foreground contamination model.
To assess the impact of stellar membership selection, we repeat the Jeans analysis by treating all stars with membership probabilities $P_{\mathrm{mem}}>0.1$, $0.5$, and $0.9$ as tracers.
The resulting DM density profiles are nearly identical, indicating that our inference is insensitive to the membership probability threshold.
We therefore adopt $P_{\mathrm{mem}}>0.5$ as our baseline selection.
The parameters in \texttt{GravSphere2} are assigned uniform priors by default.
We test substantially broader prior ranges and find only minor changes in the inferred inner DM density profiles, with a slight shift toward more cored profiles and correspondingly weaker FDM constraints.
For the nested sampling, \texttt{GravSphere2} uses $n_{\mathrm{live}}=500$ live points by default.
We repeat the analysis with $n_{\mathrm{live}}=1000$ and find essentially unchanged results, demonstrating that the nested sampling inference is well converged.

Finally, the Jeans analysis assumes approximate stationarity of the stellar population. 
Although FDM-induced dynamical heating can gradually alter the stellar distribution, this does not necessarily invalidate the approximation if the evolution is slow compared with the stellar dynamical timescale~\citep{2025PhRvL.134o1001Z,2026PhRvD.113b3055T}.
Numerical simulations further show that the stellar kinematics can remain well described by the steady-state Jeans equation~\citep{2023ApJ...949...68D,2026PhRvD.113b3055T}, supporting the applicability of the Jeans analysis adopted here.

\section{FDM Reconstruction} \label{appB}
\begin{figure}
	\centering
	\begin{minipage}{\linewidth}
		\centering
		\includegraphics[width=\linewidth]{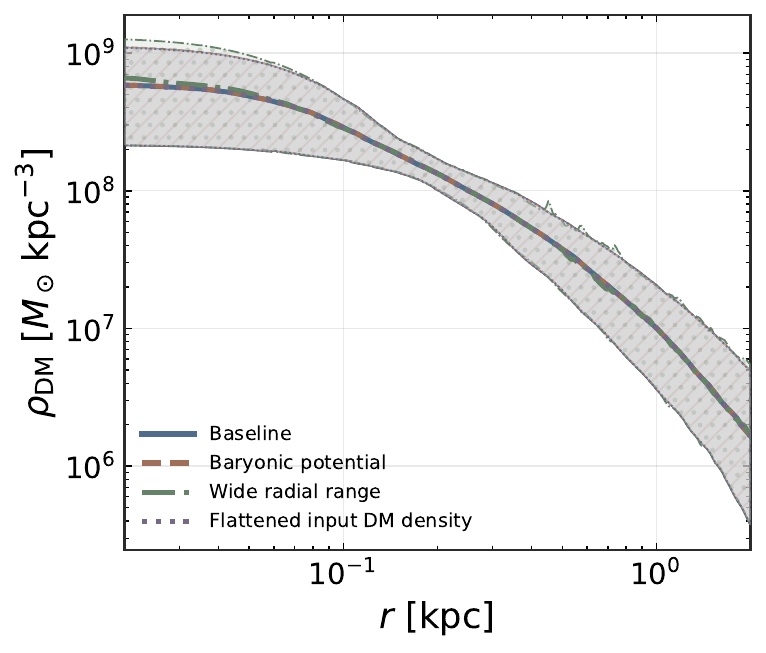}	
	\end{minipage}
    \caption{
    Comparison of the 95\% CL regions of the reconstructed DM density profiles for Leo II at $m_{\mathrm{FDM}}=10^{-21}\,\mathrm{eV}$ under different assumptions. 
    The solid region shows our baseline result, the dashed region includes the baryonic contribution to the gravitational potential, and the dash-dotted region adopts a substantially wider radial range, with the eigenstates calculated out to $\min(60\,\mathrm{kpc},r_{99})$ and the profile fitting extended to $0.01R_{1/2}\lesssim r\lesssim \min(50\,\mathrm{kpc},r_{99})$.
    The dotted region corresponds to flattening the input DM density profile at $r\lesssim0.1R_{1/2}$. 
    The good agreement among the four regions indicates that these choices have only a minor impact on the resulting DM density profiles.
    }

    \label{leo2_reconstruction_assumptions_profiles.pdf}
\end{figure}

The FDM halo reconstruction requires numerical calculations of both the gravitational potential and the corresponding eigenstates.
We compute the gravitational potential over the radial range
$10^{-4}~\mathrm{kpc}\lesssim r\lesssim r_{99.99}$,
where $r_{99.99}$ encloses $99.99\%$ of the total halo mass, providing a sufficiently broad radial domain.
The eigenstates are calculated over
$10^{-4}~\mathrm{kpc}\lesssim r\lesssim \min(20R_{1/2},r_{99})$,
where $r_{99}$ encloses $99\%$ of the total halo mass.
The mode coefficients are optimized by comparing the reconstructed and input density profiles over
$0.1R_{1/2}\lesssim r\lesssim\min(10R_{1/2},r_{99})$.

Although extending the eigenstate calculation and profile fitting to larger radii is possible, it can lead to a prohibitively large number of eigenstates at high $m_{\mathrm{FDM}}$, substantially increasing the computational cost.
Since our constraints are primarily driven by the inner halo structure, the adopted radial ranges include the vast majority of eigenstates relevant to the reconstruction while keeping the calculation computationally tractable.
The potential and eigenstate calculations extend partly into regions where the inferred DM density profile is less well constrained. However, the reconstructed and input profiles are compared over the better-constrained radial range, reducing sensitivity to uncertainties in these regions.

In principle, the baryonic contribution to the gravitational potential should also be included in the FDM reconstruction.
For the dwarf galaxies considered here, however, the gravitational potential is strongly DM dominated, and we find that including the baryonic contribution has only a minor impact on the reconstruction.
In Figure~\ref{leo2_reconstruction_assumptions_profiles.pdf}, we compare the $95\%$ CL regions of the reconstructed DM density profiles for Leo~II at $m_{\mathrm{FDM}}=10^{-21}~\mathrm{eV}$ under different assumptions, including the baryonic contribution to the gravitational potential, substantially wider radial ranges, and flattening the input DM density profile at $r\lesssim0.1R_{1/2}$.
The results show that these choices have only a minor impact on the reconstruction.

\section{Bayesian Inference and Robustness Tests} \label{appC}

\begin{figure}
	\centering
	\begin{minipage}{\linewidth}
		\centering
		\includegraphics[width=\linewidth]{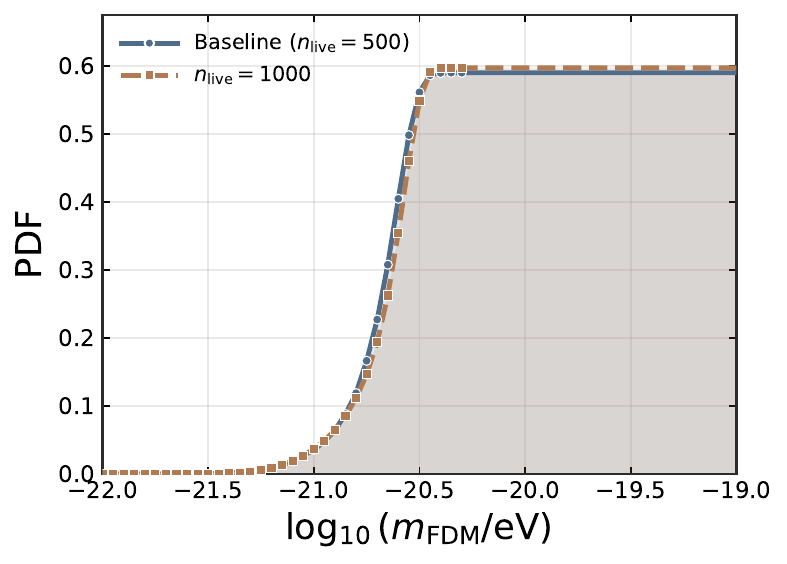}	
	\end{minipage}
    \caption{
    Comparison of the Leo~II FDM mass PDFs obtained with
    $n_{\mathrm{live}}=500$ (baseline) and $n_{\mathrm{live}}=1000$.
    The markers indicate the discrete masses at which the PDFs are evaluated.
    The good agreement demonstrates that the FDM inference is well converged.
    }
    \label{leo2_nlive1000_posterior_comparison.pdf}
\end{figure}

We evaluate the posterior of $m_{\mathrm{FDM}}$ on a discrete mass grid with a spacing of $0.05$ in $\log_{10}(m_{\mathrm{FDM}}/\mathrm{eV})$.
The grid starts at a sufficiently low mass for which the accepted posterior weight
$\sum_i w_i A_{m_{\mathrm{FDM}}}(\boldsymbol{\theta}_{\mathrm{DM},i})$
is approximately zero, and extends until this quantity approaches unity.
At larger $m_{\mathrm{FDM}}$, where essentially all \texttt{GravSphere2} posterior samples can be successfully reconstructed, we extend the posterior using its asymptotic plateau.
We do not renormalize the admissible profile space separately at each $m_{\mathrm{FDM}}$, since such renormalization could give disproportionate weight to a small subset of admissible profiles and become sensitive to numerical fluctuations when the admissible prior volume is very small.
To test the numerical convergence of the Bayesian inference, we repeat the full analysis pipeline for Leo~II using the \texttt{GravSphere2} output obtained with $n_{\mathrm{live}}=1000$, compared with our baseline choice of $n_{\mathrm{live}}=500$.
As shown in Figure~\ref{leo2_nlive1000_posterior_comparison.pdf}, the resulting $m_{\mathrm{FDM}}$ posterior is essentially unchanged, demonstrating that our inference is well converged.

We identify a successful reconstruction using two complementary criteria.
Using the JSD alone with a very stringent threshold can lead to an unnecessarily restrictive criterion.
For example, a relatively low-mass FDM model may reproduce the inner region of a cored density profile well while exhibiting small fluctuations at larger radii, preventing the global JSD from becoming arbitrarily small.
Conversely, adopting a loose JSD threshold alone can retain reconstructions that reproduce the overall profile shape but fit the inner region poorly.
We therefore combine a global JSD requirement, $\mathrm{JSD}\leq10^{-5}$, with an additional requirement on the inner profile deviation, $d_{\min}\leq0.1$.
The former ensures overall agreement between the reconstructed and input profiles without being overly sensitive to small outer fluctuations, while the latter prevents reconstructions with a poor fit to the inner density profile from being accepted.
The radius at which the inner deviation is evaluated is not unique, and we adopt the minimum fitting radius, $r_{\min}$, as a natural choice.
As expected, loosening or tightening these reconstruction criteria weakens or strengthens the resulting lower limits on $m_{\mathrm{FDM}}$, respectively.
For example, increasing the inner deviation threshold from $d_{\min}=0.1$ to $0.2$ weakens the Leo~II $20{:}1$ PR lower limit by about $0.2$ dex, without changing our qualitative conclusions.
However, $d_{\min}=0.2$ permits a noticeable mismatch in the innermost fitted region, as illustrated in Figure~\ref{cusp_profile_scan.pdf}, and thus represents an overly permissive criterion.
Our baseline criteria are therefore empirical choices designed to balance overly restrictive and overly permissive reconstruction requirements.

\bibliography{sample701}{}
\bibliographystyle{aasjournalv7}

\end{document}